\documentclass[conference,a4paper,10pt]{IEEEtran}
\IEEEoverridecommandlockouts
\usepackage{cite}
\usepackage{amsmath,amssymb,amsfonts}
\usepackage{algorithmic}
\usepackage{algorithm}

\usepackage{graphicx}
\usepackage{booktabs}
\usepackage{balance}
\usepackage{textcomp}
\usepackage{xcolor}
\usepackage{url}
\usepackage[a4paper,top=19mm,bottom=43mm,left=13mm,right=13mm,columnsep=6.3mm,noheadfoot]{geometry}

\newcommand{\cells}{s}          % число ячеек (размер сети)
\newcommand{\sdepth}{d}         % standard depth (БЕЗ входного уровня)
\begin{document}
\pagestyle{empty}
\bstctlcite{date2027:BSTcontrol}

\title{Constructive Generation of Technology-Mapped Area--Delay Pareto Fronts for Prefix Adders}
\author{
\IEEEauthorblockN{
Sergei Alexeevich Romanov\textsuperscript{1},
Dmitrii Minenkov\textsuperscript{1}, and
Dmitrii Kaplun\textsuperscript{1}\textsuperscript{2}
}
\IEEEauthorblockA{
\textsuperscript{1}\textit{Intelligent Devices Institute, Saint Petersburg Electrotechnical University ``LETI''}\\
\textsuperscript{2}\textit{China University of Mining and Technology (CUMT)}\\
saromanov@etu.ru, dvminenkov@etu.ru, dikaplun@etu.ru
}
}

\maketitle
\thispagestyle{empty}

\begin{abstract}
The minimal-area prefix adder under a delay constraint is traditionally
selected from a few classical topologies or, more recently, found by
design-space search (DSE). DSE methods such as PrefixGPT can cover the
area--delay trade-off better than any fixed topology, but require hours
of training and do not transfer well across widths, technology libraries,
or synthesis flows. We show that this per-width search bottleneck can be
eliminated by constructive generation: mining high-quality designs found
by state-of-the-art DSE reveals recurring topological patterns, from
which we derive analytical generator families that produce mapped
area--delay trade-off fronts across bit widths in seconds. Evaluated
through a reproducible pipeline across two libraries (ASAP7, Nangate45) and
multiple synthesis flows, the constructive fronts outperform all known
prefix constructions and remain competitive with the search-generated
fronts in coverage. They also scale to larger bit widths without
per-width search or retraining.
\end{abstract}

\section{Introduction}
Parallel prefix networks are the core of fast adders and, more
generally, of any datapath built on associative reductions (summation,
popcount, attention masks)~\cite{harris2003taxonomy}. In a standard-cell flow the designer is typically given a delay budget and seeks the minimum-area adder that meets it. Traditionally, the choice was limited to a handful of classical topologies and their parametric families, such as Brent--Kung~\cite{brentkung1982}, Kogge--Stone~\cite{kogge1973}, Sklansky~\cite{sklansky1960}, and others. Each of them offers only a single point or a narrow curve in the area--delay space. Recently, design-space exploration (DSE) methods such as PrefixRL~\cite{roy2021prefixrl}, ArithTreeRL~\cite{lai2024arithtreerl}, and PrefixGPT~\cite{DBLP:conf/aaai/DingNSQ26} fill this gap: they empirically trace the mapped area--delay Pareto front and can outperform any fixed topology. However, DSE requires hours of training per width and does not transfer across bit-widths, technology libraries, or synthesis flows.

Moreover, the raw search space grows as
$2^{\Theta(N^2)}$~\cite{roy2021prefixrl}, making exhaustive
enumeration impractical for $N \ge 16$. Yet this vast
combinatorial space is navigated remarkably easily: an MCTS agent
with as few as 50 rollouts per depth already matches or beats every
classical family for $N\!=\!64$. Such efficiency in an exponentially
large space suggests that high-quality designs are not scattered
randomly but concentrated in a small, accessible region of the design space.

Well before DSE, a rich theoretical literature established
fundamental bounds relating the size and depth of prefix
networks.  Snir's bound $s + d \ge 2N - 2$~\cite{snir1986exact}
and the Fibonacci barrier of Zhu et al.~\cite{zhu2006}
characterise when equality in Snir's bound can be attained.
Networks that attain it are called zero-deficient (ZD).
A sequence of constructive
results~\cite{snir1986exact,lakshmivarahan1987,lin1999new,%
zhu2006,sheeran2006} provides various algorithms for constructing ZD
networks.

However, structural optimality alone does not guarantee practical quality.
After technology mapping, delay is governed not only by logical depth but
also by fan-out, buffer insertion, and wire capacitance~\cite{harris2003taxonomy,harris2003logical,huang2000effect,sutherland1999logical}.
A high-fanout node becomes a chain of buffers in the mapped netlist;
a network with many horizontal tracks suffers elevated wire capacitance.
The technology library and synthesis flow thus act as a filter: structurally dominant
architectures may lose to seemingly suboptimal ones once physical effects are accounted for~\cite{knowles1999family}.

In this work we adopt a data-driven approach.  We generate
several thousand high-quality prefix networks for widths
$N \in \{16, 32, 48\}$ using state-of-the-art search methods
(ArithTreeRL~\cite{lai2024arithtreerl} and PrefixGPT~\cite{DBLP:conf/aaai/DingNSQ26}), retain
only the zero-deficient networks, and identify recurring
structural patterns among them. From these patterns we derive a family of deterministic generators
that are competitive with search-generated fronts, without any
per-width retraining or further exploration. Crucially, the
pattern discovery is performed once; the resulting generators instantiate
analytically for any width $N$ and apply uniformly across
technology libraries and synthesis flows.

Our contributions are as follows:
\begin{enumerate}
  \item \textbf{A constructive-generation paradigm for prefix
        adders.}  We present the first
        systematic enumeration and structural analysis of the
        zero-deficiency manifold: counting sequences for
        $\#\mathrm{ZD}(N)$ and the
        super-exponential sparsity of ZD networks among all
        valid prefix networks.

  \item \textbf{Three deterministic generator families.}  TBKP,
        gtbk (walk and Lin-DP variants), and
        \texttt{tail\_burst} collectively cover the full ZD depth
        range $[d_{\min}(N),\, N{-}1]$ without per-width search,
        retraining, or feedback from technology mapping.

  \item \textbf{A reproducible evaluation across libraries and
        flows.}  We provide a unified implementation that includes
        all known ZD constructions from the literature alongside our generators, evaluated in
        a unified pipeline on ASAP7 and Nangate45 across eight
        synthesis flows.
        Code and data are available at
        \url{https://github.com/sarmnv/prefix-adder-generators}.
\end{enumerate}

\section{Background and related works}
\label{sec:background}

\subsection{Prefix Networks and its construction}
\label{subsec:prefix}

A prefix network computes, for an associative (not necessarily
commutative) operation $\bullet$, all prefixes
$Y_i = x_i \bullet \cdots \bullet x_1$.  It is drawn as a
directed acyclic graph (DAG) whose nodes have fan-in two.
Following~\cite{roy2014towards,roy2021prefixrl}, we represent a
network of width $N$ by a lower-triangular binary matrix
$M \in \{0,1\}^{N \times N}$, where $M_{i,j} = 1$ iff the prefix
$[0,i]$ consumes $[0,j]$ as a direct operand.  The diagonal and
column~0 are always~1, and the remaining 1s are the \emph{cells}.
A network is \emph{valid} if every cell's operands are themselves
available; this is the cascade condition, checkable in $O(N^2)$.

Three key structural metrics are defined on this representation.
The \emph{size} $s$ is the number of cells, including column~0.
The \emph{depth} $d$ is the height of the cascade-dependency
graph, measured in logic levels excluding the input level.
The \emph{fan-out} $f$ is the maximum number of consumers of any
node, including the primary inputs at level~0.

Every valid network satisfies Snir's bound~\cite{snir1986exact}:
\begin{equation}\label{eq:snir}
s + d \ge 2N - 2.
\end{equation}
Networks attaining equality are
called \emph{zero-deficient} (ZD), and they are exactly the
Pareto-optimal points in the structural (depth, size) plane.
Zhu et al.~\cite{zhu2006} further proved the \emph{Fibonacci
barrier}: the minimum ZD depth for width~$N$ is
\begin{equation}\label{eq:dmin}
  d_{\min}(N) = \min\{t : F(t) \ge N+1\} - 3,
\end{equation}
where $F(1)=F(2)=1$ are Fibonacci numbers.  For
$d < d_{\min}(N)$ no ZD network exists.

A sequence of constructive results has progressively lowered the
minimum achievable ZD depth.  Snir~\cite{snir1986exact} gave
constructions for all depths $2\lceil\lg N\rceil - 2 \le d \le
N-1$, and subsequent
works~\cite{lakshmivarahan1987,lin1999new} pushed this minimum
further down.  Finally, Zhu et al.~\cite{zhu2006} proved the
Fibonacci barrier~\eqref{eq:dmin}, showed it to be tight, and
gave a construction covering the full ZD range.

In parallel, a series of works addressed the practical need for
bounded fan-out. Constructions with $f \le 4$
(H4~\cite{lin2003constructing}, Z4~\cite{Linz4},
WE4~\cite{lin2004new}, SU4~\cite{LIN_SU4}) and $f \le 2$
(L~\cite{lin1999optimal}, C2~\cite{lin2009straightforward})
progressively pushed the minimum ZD depth lower, though most of
these produce a single point rather than the full front.
The exception is Sheeran and
Parberry~\cite{sheeran2006}, whose construction with $f \le 2$
covers the full depth range from the minimum achievable for this case depth to
$N-1$.

In parallel, a complementary line of work addressed the related
problem of finding a size-optimal network at a prescribed depth.
Zimmermann~\cite{zimmermann1996non} proposed a
compression/expansion heuristic that generates one network per
depth in polynomial time, though without a guarantee of
optimality at fast depths.  Roy et
al.~\cite{roy2014towards} used branch-and-bound enumeration to
find provably optimal networks for small widths ($N \le 16$).
Most recently, Lin et al.~\cite{lin2024} presented a dynamic
programming algorithm that, for any $N$ and
$D \le 2\lceil \log_2 N \rceil$, constructs a minimum-size
prefix network in $O(N^4 \log N)$ time.
Since depths beyond $2\lceil \log_2 N \rceil$ already exceed the
Fibonacci barrier~\eqref{eq:dmin}, Lin et al.'s algorithm
together with Zhu et al.'s construction close the problem of
building a minimum-size network at any given depth.

Beyond depth--size optimality, area--delay--power-driven synthesis and procedural prefix optimization have been extensively studied~\cite{liu2007optimum,roy2016polynomial,moto2018prefix,kaneko2019novel,kaneko2020insertion,kaneko2021minimum,kaneko2023macro}. Related depth- and delay-optimal constructions were developed in~\cite{brenner2022constructing,brenner2024delay}.

\subsection{Size and structure of the ZD set}
\label{subsec:zdset}

Despite forming a one-dimensional Pareto front in the $(d,s)$
plane, the ZD manifold contains a large number of distinct
networks.  Table~\ref{tab:zd-counts} reports the results of
exhaustive enumeration via BFS from the ripple network (adding
one cell per step while preserving the cascade condition and
decreasing depth by exactly one).  The count $\#\mathrm{ZD}(N)$
grows empirically as $\sim 2.7^N$, reaching $103\,601$ at $N = 17$. Neither sequence appears in
the OEIS as of the time of writing, confirming that the
combinatorial structure of the ZD manifold has not been previously
enumerated.

This exponential growth, however, is negligible compared to the total number of valid networks, which grows as $2^{\Theta(N^2)}$, so the
\emph{fraction} of ZD networks among all valid ones decays
super-exponentially.  At $N = 8$ the ratio is already
$26 / 332\,632 \approx 2^{-13.6}$; at larger $N$ it becomes
negligible. A random valid matrix is almost never ZD.

\begin{table}[t]
\centering
\caption{Enumeration of ZD and valid prefix networks.}
\label{tab:zd-counts}
\small
\begin{tabular}{@{}rrrr@{}}
\toprule
$N$ & $\#\mathrm{ZD}(N)$ & $\#\mathrm{Valid}(N)$ &
$\#\mathrm{ZD}/\#\mathrm{Valid}$ \\
\midrule
 3 &        1 &          2 & $0.500$ \\
 4 &        2 &          7 & $0.286$ \\
 5 &        3 &         43 & $0.070$ \\
 6 &        6 &        471 & $0.013$ \\
 7 &       12 &      9\,296 & $0.0013$ \\
 8 &       26 &    332\,632 & $7.8 \times 10^{-5}$ \\
12 &      808 &           not computed & not computed \\
16 &   37\,869 &           not computed & not computed \\
\bottomrule
\end{tabular}
\end{table}

ZD networks are also not uniformly distributed across depths:
at a single depth there can be many distinct ZD matrices (e.g.,
$126$ for $N = 12$, $d = 7$). Existing constructive
methods~\cite{snir1986exact,lin1999new,zhu2006} produce a single
canonical representative at each depth, but this point is not
necessarily the best choice after technology mapping, because
different ZD networks at the same depth can have vastly different
fan-out profiles and wire spans, leading to mapped delays that
differ significantly. In other words, the ZD invariant
guarantees structural optimality in the $(d,s)$ plane but says
nothing about practical quality, and the ``right'' ZD network for
a given depth cannot be selected without exploring the full
manifold.

Yet exhaustive exploration of the ZD manifold is impractical.
Although the ZD set is exponentially sparse relative to the space
of all valid networks, it still contains thousands of networks
per depth at moderate widths, and no structural characterization
is known that would identify the physically promising subset
without enumeration.  We therefore seek \emph{parametric
generators} that deterministically sample the productive regions
of the ZD manifold---those that map well to physical silicon without search.

\section{Mining Topological Patterns and Deriving Generators}
\label{sec:generators}

To derive constructive generators of good ZD points, we generated several
thousand high-quality prefix networks for widths
$N \in \{16, 32, 48\}$ using state-of-the-art search method
PrefixGPT~\cite{DBLP:conf/aaai/DingNSQ26}. Each
candidate was mapped through a reproducible
Yosys\,$\to$\,ABC\,$\to$\,OpenSTA pipeline on two PDKs
(ASAP7 and Nangate45) at the logic-synthesis level
(no place-and-route). We then
used LLM-based agents to analyse the retained cascade matrices
for recurring topological motifs.

\subsection{Generator families}
\label{sec:families}

The goal of the pattern analysis was to derive a constructive algorithm
rather than to catalogue patterns: a deterministic rule that moves through
the space of valid prefix matrices, one local edit at a time, while preserving the ZD invariant.
Our approach is based on a single idea: start from a
known network and transform its cascade matrix step by step,
staying on the ZD manifold.  The walk can proceed in either
direction --- downward from the ripple network (adding sparse
bypasses) or upward from a dense seed (pruning cells one at a
time). In both cases,
LLM-based agents assisted in identifying the productive edit
rule: the specific local transformation that preserves the ZD
invariant while moving to an adjacent depth.

For the upward walk, the starting point was a standard baseline:
the Brent--Kung network, pruned to zero deficiency.  With the help
of an LLM agent, we searched for a deterministic rule that updates
the matrix while preserving the ZD invariant; this produced the
TBKP family, which walks
from the pruned Brent--Kung seed down to the ripple, covering
depths $[d_{\mathrm{TBK}},\, N{-}1]$.

The walk was then generalised along two axes.  First, the seed:
\textbf{gtbk\_walk} accepts any seed that prunes to zero
deficiency (seeds that do not are dropped), and different removal
orders yield many topologies per depth instead of one. Second,
the depth floor: \textbf{gtbk\_lin} uses size-optimal seeds
computed by the Lin--DP dynamic program at depths below the
Brent--Kung base, reaching down to the Fibonacci bound
$d_{\min}(N)$ and closing the gap left by TBKP.

In parallel, the downward direction from ripple yielded the
closed-form \textbf{tail\_burst} family, which covers the sparse tail
zone $[N/2,\, N{-}1]$.

\paragraph{Truncated Brent--Kung walk (TBKP)}

The Brent--Kung network, after pruning to zero deficiency, retains
a few excess cells ($\lfloor\log_2 N\rfloor-2$ for power-of-two widths): its carry-distribution
tree mirrors the reduction tree instead of being a minimal cascade of
that depth. Pruning the excess cells without growing the depth yields
the truncated BK (TBK), a dense ZD matrix.
TBKP walks from TBK to ripple:
at each step it removes the bottom cell of a column chain, accepting
only removals that keep the cascade valid and increase the depth by
exactly one. Such a removal keeps $\cells+\sdepth$ unchanged, so the
walk never leaves the ZD frontier.

\begin{algorithm}[t]
\caption{GeneralizedChainBottomWalk}
\label{alg:gtbk}
\begin{algorithmic}[1]
\REQUIRE width $N$, seed generator $G$, removal orders $O$, trials $T$
\ENSURE ZD topologies visited along all walks
\STATE $M \leftarrow \mathrm{Prune}(G(N))$
\IF{$\neg \mathrm{valid}(M) \,\vee\, \Delta(M) \neq 0$} \RETURN $\emptyset$
\ENDIF
\FOR{$order \in O$}
  \STATE $trials \leftarrow T$ if $order = random$, else $1$
  \FOR{$t = 1$ \TO $trials$}
    \STATE $M' \leftarrow M$; $\mathit{record}(M')$
    \REPEAT[at most $N^2$ steps]
      \STATE $\mathit{cand} \leftarrow$ chain-bottom cells of $M'$,
             ordered by $order$ (seeded crc32 shuffle if $random$)
      \STATE remove the first candidate keeping $\mathrm{valid}$
             and $\sdepth(M'){+}1$; \textbf{stop} if none
      \STATE $\mathit{record}(M')$
    \UNTIL{$\sdepth(M') = N{-}1$}
  \ENDFOR
\ENDFOR
\RETURN $\bigcup \mathit{records}$ (deduplicated by matrix hash)
\end{algorithmic}
\end{algorithm}

Empirically, from every valid ZD network of depth $d < N{-}1$
there exists a one-cell removal that preserves cascade validity
and yields depth $d+1$. We verified this exhaustively over all
$10{,}176{,}769$ ZD networks of widths $N \le 21$, and by
running TBKP and Algorithm~\ref{alg:gtbk} for every
width $N = 2, 3, \ldots, 512$ without encountering a dead end.
A partial proof exists; the one open step has no counterexample
in the verified range.

In total, TBKP produces exactly one ZD topology per depth
across the range $[d_{\mathrm{TBK}}, N{-}1]$, with no gaps
and no per-depth solver invocation.

\paragraph{Generalized TBKP}

The same step mechanism (Algorithm~\ref{alg:gtbk}) generalises
along two axes: seeds and orders.  Seeds can be any
topology, including classical networks or exact size-optimal
networks from the Lin--DP~\cite{lin2024} topologies. Orders comprise six
deterministic removal orders (row/col/span,
ascending/descending) plus seeded random trials, so that a single
seed yields many networks per depth instead of one.
\texttt{gtbk\_lin} applies the walk to Lin--DP
seeds at depths
$\lceil\lg N\rceil, \ldots, \lceil\lg N\rceil{+}7$.  For seed
depths below the Fibonacci bound $d_{\min}(N)$ no ZD network
exists: the Lin--DP solution is size-optimal but carries positive
deficiency, and since the walk preserves deficiency, such seeds
emit nothing. Coverage therefore starts exactly at
$d_{\min}(N)$. With a BK seed and lexicographic removal order,
the walk reduces to TBKP.

\textbf{Tail family (tail\_burst).}
The family is built on the ripple network $R_N$ ($\sdepth = N{-}1$,
$\cells = N{-}1$).  A \emph{suffix burst} of length $L$ in row $i$ adds
the block $\{M[i,c] : c \in [i{-}L,\, i{-}1]\}$ to the ripple row: a
short chain precomputing the suffix prefixes of bits $[i{-}L\,..\,i]$
directly from the primary inputs, so that the row output assembles the
full prefix from an $(i{-}L)$-deep carry and an $(L{+}1)$-level suffix.
Cascade validity is automatic, because the cascade partner of every
added cell is a diagonal primary input that always exists.  For
$i \ge 2L{+}1$ the network depth drops by exactly $L$ while the cell
count grows by $L$.  Zero deficiency is therefore an invariant of the
construction, not a post-hoc filter: a single burst of length $L$
gives one ZD point ($\cells = N{-}1{+}L$, $\sdepth = N{-}1{-}L$),
realized by many row placements.

The simplest member of the tail zone is Single-Skip: one long bridge
cell $(N{-}1, k)$, $k \in [\lceil N/2\rceil,\, N{-}2]$, which
legalizes into a vertical chain in column $k$.  Single-Skip reaches
every depth of the tail zone but with a single topology per depth, and
after synthesis it typically collapses to the ripple point.  The
productive tail structures are instead ripple plus a few \emph{short}
local jumps.  The generator therefore enumerates four types of
candidates: (i)~a single suffix burst in one row; (ii)~two span-1 cells
$(i, i{-}1)$ and $(j, j{-}1)$ in two rows; (iii)~two suffix bursts in
two rows, capped per depth; and (iv)~the last-carry bridge
$(N{-}1, N{-}2)$ added to every constructed network.  Every candidate
is filtered by $\mathrm{valid}(M) \wedge \Delta(M) = 0$.

Enumerating all single bursts requires $O(N^2)$ candidate checks, and
including pairs increases the naive count to $O(N^4)$.
This yields 189 networks at
$N{=}16$ (1.4\,s), 2588 at $N{=}48$ (94\,s), and 4765 at $N{=}64$
(minutes, single core), with depth range exactly $[N/2,\, N{-}1]$.
The family densely samples the tail zone where search consistently
places good designs, while Single-Skip alone provides only one topology
per depth in this zone.
Table~\ref{tab:families} summarises the derived families: seed, depth range, number of networks at $N{=}48$, and generation time.

\begin{table}[t]
\caption{Derived families: seed, depth range, networks at $N{=}48$,
generation time.}
\label{tab:families}
\centering\footnotesize
\begin{tabular}{l l c c}
\toprule
Family & Seed / start & \#nets ($N{=}48$) & Time \\
\midrule
tail\_burst & ripple $+$ bursts & 2588 & 94\,s \\
TBKP & truncated BK ($d_{BK}$) & 39 & 0.03\,s \\
gtbk\_walk & any classic (BK default) & 567 & 0.26\,s \\
gtbk\_lin & Lin-DP, $d_0=\lceil\lg N\rceil..{+}7$ & 568 & 1.4\,s \\
\bottomrule
\end{tabular}
\end{table}

\section{Experimental Evaluation}

% ------------------------------------------------------------------
\subsection{Setup}
All experiments were run on a single Intel Core i5-10600KF 6-core
CPU with 32\,GB RAM, except PrefixGPT training, which used one
NVIDIA GeForce RTX~3080 GPU.  We used open-source tools
throughout: ABC~1.01, Yosys~0.66, mockturtle~v0.3, and OpenROAD
with OpenSTA~3.1.0, targeting the Nangate45 and ASAP7
standard-cell libraries.  All netlists passed functional
verification against a behavioral reference adder using Icarus
Verilog~12.0.  We evaluated widths $N \in \{16, 24, 32, 48\}$,
with $N{=}64$ and $N{=}128$ for scalability.  The main results
are obtained with a single fixed post-route flow, with area and
delay measured after placement and routing.  For cross-flow
validation we repeat the main experiment with seven alternative
flows (ABC, Yosys, and mockturtle logic synthesis, each with and
without P\&R; Section~\ref{sec:crossflow}).

We compare four classes of methods: classical topologies, known
ZD constructions, our derived families, and search-based methods.
For the search class we use PrefixGPT in two modes: generic-reward
runs (area, delay, area--delay product) and runs retrained per
(PDK, mapper, reward) combination.

% ------------------------------------------------------------------
\subsection{Coverage of Mapped Pareto Fronts}
\label{sec:fronts}
Table~\ref{tab:coverage} reports, for the post-route flow, the
hypervolume (HV) of each class's Pareto front taken in isolation,
divided by the hypervolume of the union front of all classes; a
value of 1.00 means the class alone reproduces the entire
achievable volume.  Two facts stand out.

\begin{figure}[t]
\centering
\includegraphics[width=\columnwidth]{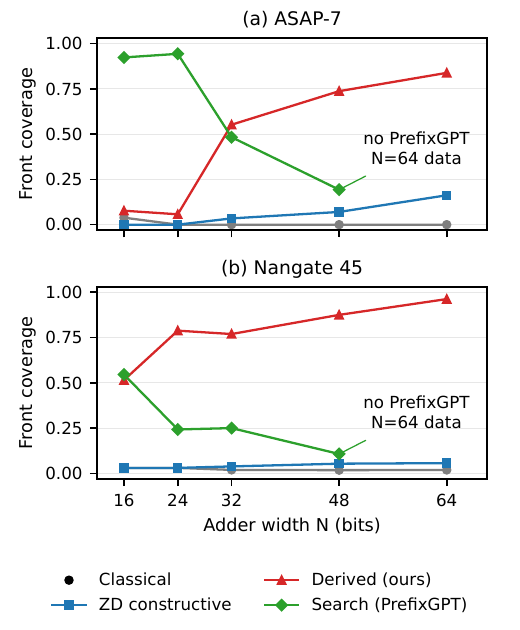}
\caption{Front membership (fraction of union-front points) as a
function of width $N$ for each class.}
\label{fig:coverage}
\end{figure}

First, in terms of front \emph{membership} --- the fraction of
union-front points that a class contributes --- neither the
classical nor the known ZD constructions form a front.  For
$N \le 48$ their membership never exceeds $0.04$ and $0.07$,
respectively, even though every known ZD construction is
analytically optimal (zero-deficient).  Their HV shares in
Table~\ref{tab:coverage} are earned by the extreme corner points
(best area, best delay) that they alone own: a single extreme
point can account for a large fraction of the hypervolume while
leaving the trade-off curve itself uncovered.  Figure~\ref{fig:coverage}
shows membership as a function of $N$.

\begin{figure}[t]
\centering
\includegraphics[width=\columnwidth]{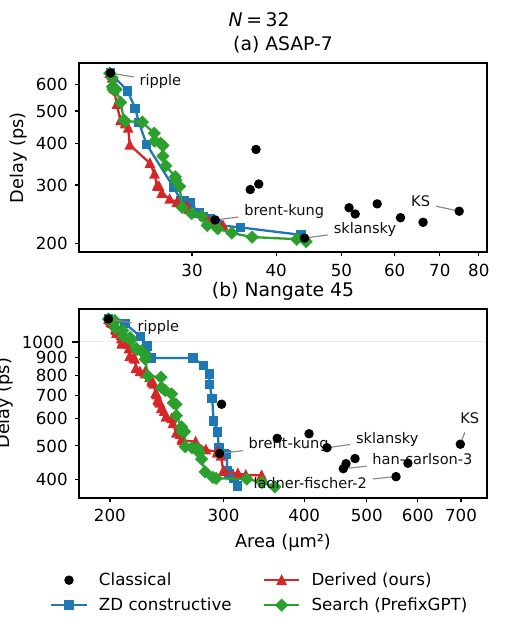}
\caption{Mapped area--delay fronts at $N{=}32$ (post-route flow):
classical topologies (black), known ZD
constructions (blue), derived (red), PrefixGPT search
(green).}
\label{fig:fronts}
\end{figure}

Second, our constructive fronts hold $0.77$--$1.00$ of the union
hypervolume and \emph{grow} with width ($0.79/0.94$ at $N{=}16$
to $1.00$ at $N{=}64$), while search essentially exhausts the
front at $N{=}16$--$24$ ($0.97$--$1.00$) and declines to
$0.90$--$0.91$ at $N{=}48$, with no data beyond, as each new
width costs hours of retraining.  At $N{=}32$ the derived
families contribute
14--38 of the union front's exclusive points (search: 11--12; classical:
0); Fig.~\ref{fig:fronts} shows the corresponding fronts.

\begin{table}[t]
\caption{Hypervolume (HV) of each class's own Pareto front,
normalized to the hypervolume of the union front.}
\label{tab:coverage}
\centering\footnotesize
\setlength{\tabcolsep}{4pt}
\begin{tabular}{l cccc cccc}
\toprule
 & \multicolumn{4}{c}{ASAP7} & \multicolumn{4}{c}{Nangate45} \\
\cmidrule(lr){2-5}\cmidrule(lr){6-9}
$N$ & Class. & ZD & Ours & Search & Class. & ZD & Ours & Search \\
\midrule
16 & 0.36 & 0.78 & 0.79 & 1.00 & 0.67 & 0.80 & 0.94 & 0.98 \\
24 & 0.35 & 0.73 & 0.77 & 1.00 & 0.38 & 0.71 & 0.95 & 0.97 \\
32 & 0.66 & 0.92 & 0.97 & 0.96 & 0.55 & 0.78 & 0.97 & 0.96 \\
48 & 0.70 & 0.95 & 0.98 & 0.90 & 0.37 & 0.68 & 0.99 & 0.91 \\
64 & 0.70 & 0.97 & 1.00 & ---  & 0.56 & 0.84 & 1.00 & ---  \\
\bottomrule
\end{tabular}
\end{table}

\subsection{Comparison with PrefixGPT}
\label{sec:prefixgpt}

Search covers the trade-off well only at small widths and at a
high computational cost.  At $N{=}48$ PrefixGPT's reward runs
span 18 series of ${\sim}$1600 rollouts each (the area series
converges to only 87) and yield ${\sim}$3.1k unique networks, yet
cover only 11--19\% of the post-route union front.

Search does retain one advantage: the low-delay corner.  At the
logic level, its delay-reward runs reach 8--13\% lower best delay
than any derived network at \emph{every} width and on both PDKs
(e.g.\ 159.6\,ps vs.\ 173.7\,ps at $N{=}48$, ASAP7;
254.8\,ps vs.\ 291.1\,ps on Nangate45), and it is these few
points that constitute search's exclusive contribution to the
post-route front (5--11 points at $N{=}48$).  After placement and
routing the gap narrows sharply on Nangate45 (445.1\,ps
vs.\ 452.7\,ps) while a margin remains on ASAP7 (238.7\,ps
vs.\ 274.2\,ps).

The two approaches are therefore complementary rather than
competing: our generators produce the trade-off \emph{front} in
seconds, and a delay-reward search run can be used on top to
probe the low-delay extreme when it matters.  By best
area--delay product on the post-route flow the constructive front
wins on both PDKs (11\,651 vs.\ 12\,251\,$\mu$m$^2\!\cdot\!$ps
ASAP7; 204.8k vs.\ 208.7k Nangate45); across all seven synthesis
flows the constructive front leads on every one.  We conclude
that search is a good \emph{explorer} of extreme points, but the
\emph{front} itself is built better and four orders of magnitude
cheaper by constructive generation---seconds vs.\ GPU-hours, with
no retraining across widths, PDKs, or flows.

\subsection{Front Quality per Generated Network}
\label{sec:efficiency}

\begin{figure}[t]
\centering
\includegraphics[width=\columnwidth]{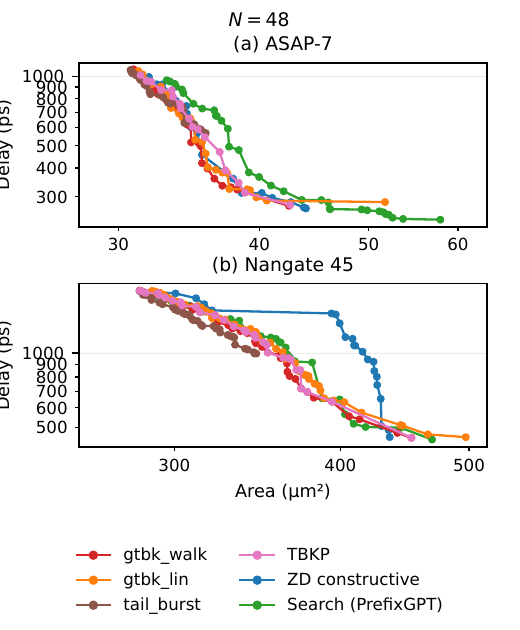}
\caption{Mapped fronts of the generator families at $N{=}48$
(post-route flow): our four derived families individually
(gtbk\_walk, gtbk\_lin, \texttt{tail\_burst}, TBKP), all known ZD
constructions pooled, and PrefixGPT search; (a)~ASAP7,
(b)~Nangate45.}
\label{fig:methods}
\end{figure}

Fig.~\ref{fig:methods} shows the mapped fronts of the individual
generator families at $N{=}48$ (post-route flow), and
Table~\ref{tab:efficiency} reports each family's solo hypervolume
share and network count.  Three facts stand out.

First, each walk-based family \emph{individually} reconstructs
almost the whole trade-off curve: gtbk\_walk, gtbk\_lin, and TBKP
achieve solo shares of 0.91--0.98, while \texttt{tail\_burst}
alone densely covers the tail zone (0.67/0.74).  Second, pooling
\emph{all} known ZD constructions still traces only a narrow band
of the front: one formula per depth gives no diversity within a
depth, so their front membership is near zero even though their
hypervolume shares in Table~\ref{tab:efficiency} are large (Zhu:
0.92 on ASAP7, 0.65 on Nangate45).  Third, quality does not
require mass: TBKP turns 39 networks into 0.94/0.91 of the union
hypervolume, and the gtbk families reach 0.91--0.98 with
${\sim}$570 networks.  Single classical topologies (Brent--Kung,
Kogge--Stone) achieve at most 0.65/0.25.

The key insight is that dense sampling \emph{along the ZD
manifold} converts a handful of networks into a front.  TBKP's
39-network walk is a subset of the seeded gtbk walks, so within
the derived basket it adds no unique points; its value is
compactness---0.94/0.91 of the union hypervolume from a single
sweep of $<$0.1\,s.  By comparison, PrefixGPT's best reward
series reaches only 0.84/0.81 with 14--18$\times$ as many
networks and GPU training.  Measured against the other
\emph{classes}, the same 39-network TBKP sweep covers 10.7\% of
the union front on Nangate45, comparable to the entire search
class (19.3\% on ASAP7, 10.7\% on Nangate45) and more than all
classical and known-ZD constructions combined ($\leq$7\%).  In
hypervolume the picture is starker: at $N{=}48$ and $N{=}64$,
TBKP's front alone (0.91--0.96) matches all non-derived classes
combined---PrefixGPT, classical, and known-ZD constructions
together---with a ratio (TBKP~HV / non-derived~HV) of 0.99--1.11.

\begin{table}[t]
\caption{Solo hypervolume share at $N{=}48$ (ASAP7 / Nangate45),
post-route flow.}
\label{tab:efficiency}
\centering\footnotesize
\setlength{\tabcolsep}{5pt}
\begin{tabular}{l c c c}
\toprule
Generator (class) & \#nets & ASAP7 & NG45 \\
\midrule
TBKP (ours)        & 39   & 0.94 & 0.91 \\
gtbk\_lin (ours)   & 568  & 0.97 & 0.91 \\
gtbk\_walk (ours)  & 567  & 0.98 & 0.95 \\
tail\_burst (ours) & 2588 & 0.67 & 0.74 \\
Zhu (per-depth)    & 41   & 0.92 & 0.65 \\
Zimmermann (per-depth) & 42 & 0.90 & 0.62 \\
Lin--Shih (per-depth)  & 39 & 0.92 & 0.63 \\
Snir (per-depth)   & 38   & 0.92 & 0.63 \\
Brent--Kung        & 1    & 0.65 & 0.25 \\
PrefixGPT   & 551--713 & 0.84 & 0.81 \\
\bottomrule
\end{tabular}
\end{table}

\subsection{Scalability to Larger Widths}
\label{sec:scalability}
At $N{=}64$ the derived basket comprises ${\sim}6$k unique networks
(generated in ${\sim}$5\,min single-core, dominated by the
quadratic-complexity tail\_burst family) and the full post-route sweep
(1924 points per PDK) completes with zero errors; the class comparison
of Table~\ref{tab:coverage} carries over: the derived families cover
0.84/0.96 of the union front and hold 1.00 of its hypervolume, against
$\leq$0.02 coverage for classical and $\leq$0.16 for known ZD
constructions. At $N{=}128$ the basket grows to ${\sim}25$k networks; a
rank-based subset of 224 points per PDK$\times$flow already yields a
front that is covered by the derived families entirely (100\% of the
subset front on both PDKs; classical and known ZD contribute nothing).
No generator changes, retraining, or per-width search were needed at
either width.

\subsection{Cross-Flow Robustness}
\label{sec:crossflow}
The class comparison of Section~\ref{sec:fronts} carries over to the
seven alternative flows. At $N{=}48$ the derived families hold the
largest hypervolume share on the four ABC-based flows and on
mockturtle (0.96--1.00 across both PDKs) and contribute the most
union-front points in 11 of the 14 flow$\times$PDK configurations.
Search remains the only competitive class, and its coverage lead
survives only on ASAP7---on the Yosys-based flows and \texttt{abc\_map}
(0.85/0.62/0.50 vs.\ our 0.15/0.35/0.46); on Nangate45 the derived
families lead there too. The classical and known ZD classes stay
behind on every flow (classical $\leq$0.04 of front membership).

\subsection{Replacing the Default Topology}
\label{sec:bkreplace}
A two-network recipe --- the gtbk walk and gtbk\_lin points at depths
$d_{BK}$ and $d_{BK}{+}1$---dominates the default Brent--Kung topology
in 13--14 of 16 PDK$\times$flow configurations for every width
$N\in[12,128]$, because Brent--Kung carries $\lfloor\log_2 N\rfloor-2$ cells above
the ZD bound at its own depth. The recipe is a drop-in, PDK-independent
replacement for the synthesis default.

\section{Conclusion}
\label{sec:conclusion}

We have shown that the per-width search cost in prefix-adder
design can be eliminated by constructive generation.  Mining
high-quality designs from state-of-the-art search reveals
recurring topological patterns; distilling them into deterministic
update rules on the cascade matrix yields three generator families
(TBKP, gtbk, and \texttt{tail\_burst}) that cover the full
achievable ZD depth range analytically. The constructive fronts
outperform every known prefix construction and classical topology
in mapped area--delay coverage, match or exceed search-generated
fronts, and scale to $N{=}128$ in seconds on a single CPU core.
A two-network recipe from our generators additionally dominates the
default Brent--Kung topology across widths and flows, providing a
drop-in replacement for the synthesis default.

One limitation remains: search retains an advantage at the
low-delay corner, where delay-reward runs reach 8--13\% lower
logic-level delay than any derived network, though this margin
largely evaporates after placement and routing.

Two directions remain open: validating the generators in
commercial synthesis and place-and-route flows, and using them to
restrict or seed MCTS and RL search. The former would test robustness
beyond academic tools and libraries. The latter could reduce training
cost and turn per-width exploration into refinement within a structured
subspace of the ZD manifold.

\nocite{lakshmivarahan1987,sheeran2006}
\balance
\bibliographystyle{IEEEtran}
\bibliography{sources}

\end{document}